\documentclass[conference]{IEEEtran}

\usepackage{amsmath,amssymb,amsthm}
\usepackage{mathtools}
\usepackage{bm}
\usepackage{booktabs}
\usepackage{enumitem}
\usepackage{algorithm}
\usepackage{algorithmic}
\usepackage{cite}
\usepackage{graphicx}
\usepackage{tikz}
\usetikzlibrary{arrows.meta, positioning}

\IfFileExists{math_commands.tex}{

\usepackage{xspace}

\DeclareMathOperator{\diag}{diag}

\newcommand{\C}{\mathbb{C}}

\newcommand{\Imag}{\mathrm{Im}}

\usepackage{tikz}
\usepackage[normalem]{ulem}

\usepackage{amsmath,amsfonts,bm}
\usepackage{amssymb}
\usepackage{centernot}
\usepackage{enumitem}

\usepackage{amsthm}
\theoremstyle{plain}
\newtheorem{remark}{Remark}
\newtheorem{lemma}{Lemma}

\newtheorem{corollary}{Corollary}

\newtheorem{theorem}{Theorem}
\newtheorem{definition}{Definition}

\def\1{\bm{1}}

\def\vDelta{{\bm{\Delta}}} 

\def\vbeta{{\bm{\beta}}}
\def\vxi{{\bm{\xi}}}
\def\vzero{{\bm{0}}}
\def\vone{{\bm{1}}}
\def\vmu{{\bm{\mu}}}

\def\vb{{\bm{b}}}

\def\vp{{\bm{p}}}
\def\vq{{\bm{q}}}

\def\vs{{\bm{s}}}

\def\vv{{\bm{v}}}

\def\vz{{\bm{z}}}

\def\mD{{\bm{D}}}

\def\mI{{\bm{I}}}
\def\mJ{{\bm{J}}}
\def\mK{{\bm{K}}}

\def\mM{{\bm{M}}}

\def\mR{{\bm{R}}}
\def\mS{{\bm{S}}}

\def\mU{{\bm{U}}}
\def\mV{{\bm{V}}}
\def\mW{{\bm{W}}}

\def\mY{{\bm{Y}}}

\def\mSigma{{\bm{\Sigma}}}
\def\mTheta{{\bm{\Theta}}}

\DeclareMathAlphabet{\mathsfit}{\encodingdefault}{\sfdefault}{m}{sl}
\SetMathAlphabet{\mathsfit}{bold}{\encodingdefault}{\sfdefault}{bx}{n}

\def\gC{{\mathcal{C}}}
\def\gD{{\mathcal{D}}}
\def\gE{{\mathcal{E}}}

\def\gM{{\mathcal{M}}}

\def\gS{{\mathcal{S}}}

\newcommand{\R}{\mathbb{R}}

}{}

\usepackage[colorlinks=true,linkcolor=blue,citecolor=blue,urlcolor=blue]{hyperref}

\providecommand{\C}{\mathbb{C}}
\providecommand{\R}{\mathbb{R}}

\providecommand{\Imag}{\operatorname{Im}}
\providecommand{\diag}{\operatorname{diag}}

\providecommand{\vv}{\bm{v}}      \providecommand{\vp}{\bm{p}}
\providecommand{\vq}{\bm{q}}      \providecommand{\vs}{\bm{s}}
\providecommand{\vb}{\bm{b}}      
\providecommand{\vz}{\bm{z}}      \providecommand{\vxi}{\bm{\xi}}
\providecommand{\vmu}{\bm{\mu}}   \providecommand{\vbeta}{\bm{\beta}}
\providecommand{\vpsi}{\bm{\psi}} \providecommand{\vone}{\mathbf{1}}
\providecommand{\vzero}{\mathbf{0}}
\providecommand{\vDelta}{\bm{\Delta}}
\providecommand{\mY}{\bm{Y}}      \providecommand{\mI}{\bm{I}}
\providecommand{\mJ}{\bm{J}}      \providecommand{\mD}{\bm{D}}
\providecommand{\mK}{\bm{K}}      \providecommand{\mM}{\bm{M}}
\providecommand{\mR}{\bm{R}}      \providecommand{\mS}{\bm{S}}
\providecommand{\mU}{\bm{U}}      \providecommand{\mW}{\bm{W}}
\providecommand{\mV}{\bm{V}}
\providecommand{\mTheta}{\bm{\Theta}} \providecommand{\mSigma}{\bm{\Sigma}}

\providecommand{\gM}{\mathcal{M}} 
 
\providecommand{\gC}{\mathcal{C}} 
\providecommand{\gS}{\mathcal{S}} \providecommand{\gD}{\mathcal{D}}
\providecommand{\gE}{\mathcal{E}}

\makeatletter
\@ifundefined{theorem}{\newtheorem{theorem}{Theorem}}{}
\@ifundefined{lemma}{\newtheorem{lemma}{Lemma}}{}
\@ifundefined{definition}{\newtheorem{definition}{Definition}}{}
\@ifundefined{corollary}{\newtheorem{corollary}{Corollary}}{}
\@ifundefined{remark}{\newtheorem{remark}{Remark}}{}
\makeatother

\AtBeginDocument{%
  \setlength{\abovedisplayskip}{3pt plus 1pt minus 1pt}%
  \setlength{\belowdisplayskip}{3pt plus 1pt minus 1pt}%
  \setlength{\abovedisplayshortskip}{2pt plus 1pt minus 1pt}%
  \setlength{\belowdisplayshortskip}{2pt plus 1pt minus 1pt}%
  \setlength{\jot}{1pt}%
  \setlength{\textfloatsep}{6pt plus 1pt minus 2pt}%
  \setlength{\floatsep}{5pt plus 1pt minus 1pt}%
  \setlength{\intextsep}{5pt plus 1pt minus 1pt}%
  \setlength{\abovecaptionskip}{2pt plus 1pt minus 1pt}%
  \setlength{\belowcaptionskip}{0pt}%
}
\setlist{nosep}

\IEEEoverridecommandlockouts
\begin{document}
\bstctlcite{IEEEabrvrefs}

\title{Differentially Private Synthetic Voltage Phasor Release via Power-Flow Propagation of Loads}

\author{%
Andrew Campbell, Chenyue Zhang, Anna Scaglione, and Sean Peisert
\thanks{A.~Campbell, C. Zhang, and A.~Scaglione are with the Department of Electrical and Computer Engineering, Cornell Tech, Cornell University, New York, NY 10044, USA (e-mails: \{ac2458, cz563, as337\}@cornell.edu). S.~Peisert is with Computing Sciences Research, Lawrence Berkeley National Laboratory, Berkeley, CA 94720, USA (e-mail: sppeisert@lbl.gov).}
\thanks{This research was supported in part by the Director, Cybersecurity, Energy Security, and Emergency Response (CESER) office of the U.S.\ Department of Energy, under contract DE-AC02-05CH11231.}
}

\maketitle

\begin{abstract}
We study privacy-preserving synthetic release of voltage phasor trajectories in distribution grids. Unlike standard synthetic-load release, voltage release is a pushforward problem: synthetic injections are mapped through AC power flow, and the resulting voltage law may leak both customer load records and network admittance parameters. We propose a two-stage mechanism that fits a differentially private Gaussian-mixture model to historical loads and then propagates synthetic loads through the true power-flow model. Load-record privacy follows from post-processing of the offline DP generator. For admittance privacy, we analyze the singular pushforward distribution supported on the power-flow manifold and derive a conditional probabilistic-DP bound under support-preserving Frobenius perturbations. The bound decomposes into an injection-density term and a power-flow Jacobian term. Experiments on the IEEE 123-bus feeder show that this DP-GMM-to-power-flow mechanism preserves voltage-distribution fidelity better than Gaussian output-perturbation baselines, without adding noise directly to the released phasors.
\end{abstract}

\section{Introduction}
\label{sec:intro}

Distribution-grid voltage phasors are increasingly used to train data-driven grid-operation models~\cite{meiser2024survey,shukla2025ai,gillioz2025large}, including emerging \emph{Grid Foundation Models} (GFMs)~\cite{Hamann2024FoundationModels}. These applications require coherent voltage trajectories rather than aggregate statistics or repeated queries, whose reconstruction risk depends on measurement geometry~\cite{zhang2026reconstruction}, motivating synthetic trajectory release.
Recent surveys of synthetic energy time-series generation~\cite{turowski2024review} catalogue a range of generative approaches, and several DP-aware methods have been proposed for load or meter data~\cite{ravi2022differentially,huang2022dpwgan,liu2025differentially}; however, existing synthetic-data pipelines typically address load-side utility without analyzing whether the generated voltages also leak network parameters. Releasing such data therefore raises two privacy concerns~\cite{currie2023data}. First, voltage trajectories are strongly coupled to customer load profiles measured by advanced metering infrastructure. Second, because voltages are generated through the power-flow equations, they may also reveal network parameters encoded in the admittance matrix~$\mY$~\cite{deka2020topology,liao2019urban,deka2023tutorial,yuan2023inverse,zhang2023product}.

Existing DP mechanisms address only part of this problem. Load-side mechanisms protect smart-meter or load-profile data~\cite{gergelyDream,eibl2017differential,barbosa2014lightweight,huang2022dpwgan}, but they do not provide an admittance-side guarantee for voltage trajectories generated from those loads. Network-obfuscation mechanisms protect entries or parameters of~$\mY$~\cite{fioretto2019differential,smith2021realistic,dvorkin2023differentially}, but they often fix the sparsity pattern or rely on perturbations that may break the structural constraints required by feasible power flow. Directly adding Gaussian noise to released voltages degrades the voltage distribution and fails to exploit the randomness already present in synthetic load generation.

We study a two-stage alternative. The data owner first fits a DP-GMM to historical load records and then draws synthetic load trajectories from the fitted generator. These synthetic injections are propagated through AC power flow using the true admittance matrix, and only the resulting voltage phasors are released. By the DP post-processing principle~\cite{dwork2014algorithmic}, any function of a DP output is itself DP at no additional cost; here, the AC power flow acts as a deterministic post-processing step of the DP-fitted load generator. Historical load privacy is therefore provided by the offline DP-GMM fit, and the online voltage release adds no further output noise. The remaining question---whether the same load-side randomness also limits leakage about~$\mY$---requires a separate analysis because the admittance matrix enters through the power-flow map rather than through the DP mechanism itself.

This analysis is nonstandard because active loads lie in~$\R^n$ while complex voltage phasors lie in~$\R^{2n}$, so the voltage distribution is supported on a power-flow manifold rather than on a full-dimensional subset of~$\R^{2n}$. A finite likelihood ratio between two admittance matrices requires that the adjacent networks induce the same voltage support. We therefore restrict attention to support-preserving structured perturbations of the full admittance matrix.

\begin{figure}[t]
\centering
\begin{tikzpicture}[
  font=\scriptsize,
  main/.style={draw, rounded corners=1.2pt, minimum height=7.0mm,
               minimum width=13.2mm, align=center, inner sep=1.4pt,
               fill=gray!6},
  side/.style={draw, dashed, rounded corners=1pt, minimum height=5.4mm,
               minimum width=12.6mm, align=center, inner sep=1.0pt,
               fill=white},
  arr/.style={-{Latex[length=1.25mm,width=1.25mm]}, line width=.42pt},
  darr/.style={arr, dashed}
]
\node[main] (hist) at (0,0) {historical\\loads\\$\mathcal D$};
\node[main] (gmm) at (1.62,0) {DP load\\generator\\$\varepsilon_{\rm load}$};
\node[main] (inj) at (3.24,0) {synthetic\\loads\\$\tilde{\bm p},\tilde{\bm q}$};
\node[main] (pf) at (4.86,0) {AC power\\flow};
\node[main] (out) at (6.48,0) {released\\phasors\\$\tilde{\bm v}$};
\draw[arr] (hist) -- (gmm);
\draw[arr] (gmm) -- (inj);
\draw[arr] (inj) -- (pf);
\draw[arr] (pf) -- (out);
\node[side] (sg) at (4.86,0.96) {public\\$\bm s^g$};
\node[side] (Y)  at (4.86,-0.96) {internal\\$\bm Y$};
\draw[darr] (sg) -- (pf);
\draw[darr] (Y) -- (pf);
\end{tikzpicture}
\caption{Two-stage synthetic-voltage release mechanism. A DP load generator is fitted from historical load data. Synthetic injections are then propagated through AC power flow using the internal admittance matrix~$\mY$; only the voltage phasors are released.}
\label{fig:pipeline}
\end{figure}
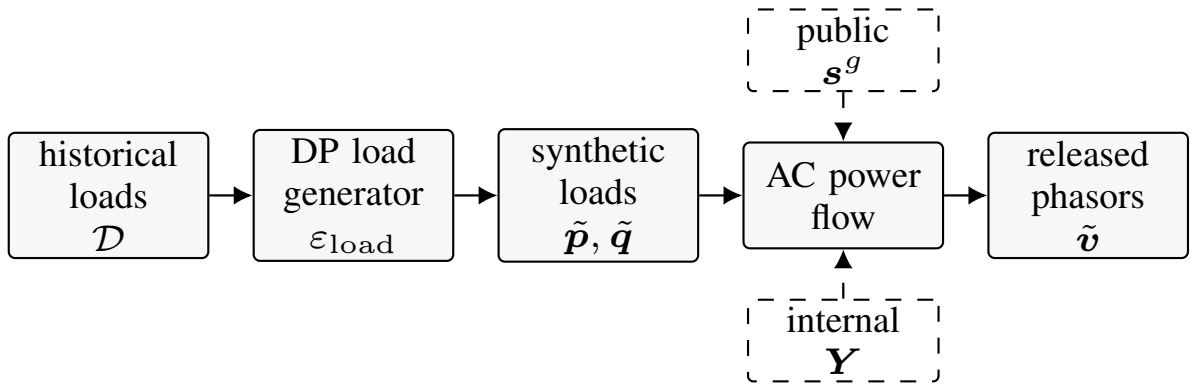

Our contributions are as follows. We formulate a two-stage synthetic-voltage release mechanism that separates offline load privacy from online admittance-side analysis. For the admittance side, under support-preserving structured $r$-adjacency and regular operating conditions, we derive a closed-form $(\varepsilon,\delta_R+\delta_{\gE})$-PDP bound whose proof decomposes the pushforward log-likelihood ratio into an injection-density term and a power-flow Jacobian term. Experiments on the IEEE 123-bus feeder confirm that the proposed mechanism achieves better voltage-distribution fidelity than baselines that add Gaussian noise directly to the voltage output.

\section{System Model and Mechanism}
\label{sec:model}

\subsection{Power-Flow and Load Model}
Consider a distribution feeder with $N$ buses and full admittance matrix $\mY_{\mathrm{full}}\in\C^{N\times N}$. Eliminating the zero-injection buses (those carrying neither load nor generation) by Kron reduction---a Schur-complement step that yields an exact equivalent model on the remaining buses---produces the reduced admittance matrix $\mY\in\C^{n\times n}$ on the $n$ retained buses; throughout, $\mY$ refers to this reduced matrix. The AC power flow map relates the complex injection $\vs_t\in\C^n$ to the retained-bus voltage $\vv_t\in\C^n$ via
\begin{equation}
\label{eq:powerflow}
\vs_t = \diag(\vv_t)\bigl(\bar\mY\bar\vv_t+\bar\vb\bigr),
\end{equation}
where $\vb\in\C^n$ is the constant-current offset induced by the slack bus. To apply standard implicit-function-theorem arguments we work with the real-valued representation $\tilde F_{\mY}:\R^{2n}\!\to\!\R^{2n}$ and its Jacobian $\mJ_{\tilde F_{\mY}}(\vv)$. A perturbation of $\mY_{\mathrm{full}}$ induces a Frobenius perturbation of $\mY$ amplified by a factor $\kappa_{\mathrm{Kron}}$ computable from network data alone, satisfying $\|\mY-\mY'\|_F\le\kappa_{\mathrm{Kron}}\|\mY_{\mathrm{full}}-\mY'_{\mathrm{full}}\|_F$~\cite[Cor.~1]{liu2025differentially}.
For the privacy analysis, the slack-induced offset~$\vb$ is treated as fixed across adjacent networks.

We adopt the convention $\vs_t=\vs_t^g-\vs_t^p$. The active load is well modeled as log-normal~\cite{liu2025differentially,munkhammar2014characterizing,kuusela2015practical}; we partition buses into $L\!\ll\!n$ classes $\gC_1,\dots,\gC_L$, treated as public metadata (e.g., from tariff class or DER ownership records), and assume that, for $k\in\gC_\ell$, the $T$-dimensional log-load over the release horizon is jointly Gaussian:
\begin{equation}
\label{eq:loadclasses}
\bigl(\log[\vp_1]_k,\dots,\log[\vp_T]_k\bigr)^{\top}\sim\mathcal N\!\bigl(\vmu^{(\ell)},\mSigma^{(\ell)}\bigr),
\end{equation}
independent across buses, with class-level power factor $\theta^{(\ell)}$ giving $[\Imag\vs_t^p]_k=\tan(\theta^{(\ell)})[\vp_t]_k$. PV generation $\vs_t^g$ is assumed public, given measured irradiance and registered PV capacity. Voltages are restricted to the feasibility set $\gS_0:=\{\vv\in\C^n:V_{\min}\!\le\!|[\vv]_k|\!\le\!V_{\max},\,\forall k\}$ (e.g.\ ANSI~C84.1), under which the power-flow Jacobian is non-singular and~\eqref{eq:powerflow} admits a unique smooth inverse $G_{\mY,t}:\R^n_+\to\gM_{\mY,t}\subset\R^{2n}$ from active loads to real-valued voltages at time $t$, with image $\gM_{\mY,t}:=G_{\mY,t}(\R^n_+)$. The dependence on the public generation profile $\{\vs_t^g\}_{t=1}^T$ is suppressed in $G_{\mY}$ and $\gM_{\mY}$ throughout.

\subsection{Two-Stage Release Mechanism}
The data owner fits a DP-GMM to the historical load records and uses the fitted model only to generate synthetic load trajectories. We instantiate the DP-GMM with the KL-divergence-minimizing fit of~\cite{liu2025differentially}; the analysis below conditions on the public class assignment and uses the corresponding class-conditional Gaussian component, and is otherwise agnostic to the fitting procedure. Given a synthetic active-load trajectory, the corresponding reactive load is obtained from the class-level power factor, and AC power flow is solved using the true admittance matrix~$\mY$. The mechanism releases only the resulting voltage trajectory; $\mY$ is used internally and is not released. Algorithm~\ref{alg:voltage_release} summarizes the offline fitting and online release steps.

\begin{algorithm}[t]
\caption{DP-Powerflow Synthetic Voltage Release}
\label{alg:voltage_release}
\begin{algorithmic}[1]
\STATE \textbf{Offline:} for each class $\ell\in[L]$, fit
       $(\tilde\vmu^{(\ell)},\tilde\mSigma^{(\ell)}_T)\!\leftarrow\!\textsc{DP-GMM}(\gD_\ell,\varepsilon_{\mathrm{load}})$
\STATE \textbf{Online:} for each bus $k\in\gC_\ell$ draw
       $\tilde\vxi_k\sim\mathcal N(\tilde\vmu^{(\ell)},\tilde\mSigma^{(\ell)}_T)$
\STATE Form $\tilde\vp_k=\exp(\tilde\vxi_k)$, $\tilde\vq_k=\tan(\theta^{(\ell)})\tilde\vp_k$
\STATE \textbf{For} $\tau=1,\dots,T$: $\tilde\vs_\tau^p\leftarrow\tilde\vp_\tau+j\tilde\vq_\tau$;\\
       \quad $\tilde\vv_\tau\leftarrow\textsc{PowerFlowSolve}(\mY,\tilde\vs_\tau^p,\vs_\tau^g)$
\STATE \textbf{Release} $\{\tilde\vv_\tau\}_{\tau=1}^T$
\end{algorithmic}
\end{algorithm}

The analysis below conditions on the realized fitted DP-GMM parameters; with slight abuse of notation, we reuse $(\vmu^{(\ell)},\mSigma^{(\ell)})$ for the fitted parameters. This separates the offline load-DP guarantee from the online admittance-side guarantee: after the generator has been fitted, the only randomness in the online release comes from the synthetic load draw.

\subsection{Structured Adjacency and Regularity Event}
We adopt the standard DP threat model used in prior work on privacy-preserving grid data release~\cite{fioretto2019differential,sandberg2015differentially}: a computationally unbounded adversary with arbitrary side information observes every released voltage trajectory. Privacy is quantified through Probabilistic DP (PDP)~\cite{machanavajjhala2008privacy}, which measures the indistinguishability of the released trajectory under adjacent admittance matrices and implies the standard $(\varepsilon,\delta)$-DP of~\cite{dwork2014algorithmic}. The admittance-side analysis does not claim unconditional topology privacy; it compares the pushforward voltage laws induced by adjacent networks in the sense of Def.~\ref{def:dual_adjacency} below.

We next specify the support-preserving structured adjacency relation, defined on the \emph{full} matrix $\mY_{\mathrm{full}}$ while restricting the reduced perturbation to the union-network sparsity pattern.

\begin{definition}
\label{def:dual_adjacency}
Two full admittance matrices $\mY_{\mathrm{full}},\mY'_{\mathrm{full}}$ with Kron reductions $\mY,\mY'$ are \emph{structured $r$-adjacent}, written $\mY'_{\mathrm{full}}\sim_r\mY_{\mathrm{full}}$, if
\begin{equation}
\label{eq:radj}
\|\mY_{\mathrm{full}}-\mY'_{\mathrm{full}}\|_F<r \quad \text{and}\quad \gM_{\mY,t}=\gM_{\mY',t}\ \forall t\in[T],
\end{equation}
and the reduced perturbation $\Delta\mY:=\mY'-\mY$ has row support contained in the union of the nonzero off-diagonal patterns of $\mY$ and $\mY'$. Here the reduced branch set refers to the nonzero off-diagonal pattern after Kron reduction, and $\gM_{\mY}=\gM_{\mY'}$ is used below as shorthand for the condition in~\eqref{eq:radj}.
\end{definition}

This definition separates three roles. The Frobenius bound controls perturbation size, the common-support condition ensures a finite likelihood ratio between the two pushforward voltage laws, and the support restriction rules out dense unstructured perturbations after Kron reduction. The guarantee covers line-parameter changes and line-switching cases satisfying Def.~\ref{def:dual_adjacency}, but not arbitrary topology changes.

\textit{Example (Line switching).} Opening a line between buses $i$ and $j$ with branch admittance $y_{ij}^{\mathrm{br}}$ changes the corresponding off-diagonal entries and the two diagonal self-admittance entries of $\mY_{\mathrm{full}}$, giving $\|\Delta\mY_{\mathrm{full}}\|_F=2|y_{ij}^{\mathrm{br}}|$. It satisfies the Frobenius part whenever $|y_{ij}^{\mathrm{br}}|<r/2$ and belongs to the structured adjacency only when the reduced pushforward supports also agree. Per-parameter metric-DP formulations~\cite{fioretto2019differential,smith2021realistic} that fix the sparsity pattern do not naturally encode this coupled line operation as one physical perturbation.

With the adjacency relation in place, we specify the regularity conditions under which the privacy bound holds.
Because the online release law is an untruncated lognormal, the Lipschitz and feasibility constants used in the proof require an operating event. For a fixed adjacent pair $(\mY,\mY')$, define
\begin{equation}
\label{eq:feasibility_event}
\begin{aligned}
\gE(\mY,\mY'):=\bigl\{&p_k^{\mY}(\tau),\,p_k^{\mY'}(\tau)\in[p^{(\ell)}_{\min},p^{(\ell)}_{\max}],\\
&\tilde\vv_\tau\in\gS_0,\ \forall k\in\gC_\ell,\,\tau\in[T]\bigr\},
\end{aligned}
\end{equation}
where $p^{\mY}_k(\tau)=\tilde p_k(\tau)$ is the actual generated load and $p^{\mY'}_k(\tau)=[G_{\mY'}^{-1}(\tilde\vv_\tau)]_k$ is the load implied by the same released voltage under~$\mY'$. Then the worst-case violation tail across the adjacency class is
\begin{equation}
\label{eq:delta_E_def}
\delta_{\gE}:=\sup_{\mY'\sim_r\mY}\Pr\bigl(\gE(\mY,\mY')^c\bigr).
\end{equation}
In Section~\ref{sec:eval} we report the empirical violation rate of $\gE(\mY,\mY')$ over the sampled adjacent perturbations as a proxy for $\delta_{\gE}$, characterizing the regularity of the tested regime rather than certifying the global supremum.

\section{Privacy Analysis}
\label{sec:priv}

We now analyze the online release after the DP-GMM has been fitted. Fix Kron reductions $\mY,\mY'$ of two structured-adjacent full admittance matrices. The same released voltage trajectory can be explained by two different implied load trajectories, one under $\mY$ and one under $\mY'$. The privacy loss is therefore the log-likelihood ratio between the two induced pushforward voltage laws.

Because $\dim\vp=n$ and $\dim\vv=2n$, the voltage law is singular with respect to Lebesgue measure on $\R^{2n}$ and supported on the $n$-dimensional manifold $\gM_{\mY}$. This dimension mismatch makes common support necessary: under different admittances, the log-likelihood ratio is finite only when the supports coincide. The one-step density below is taken with respect to the $n$-dimensional Hausdorff measure on $\gM_{\mY}$:
\begin{equation}
\label{eq:pushforward}
p_{\vv}(\vv\mid\mY)\;=\;
\frac{f_{\vp}\!\bigl(G_{\mY}^{-1}(\vv)\bigr)}{\bigl|J_{\mY}(\vv)\bigr|},
\end{equation}
where the forward volume element is $|J_{\mY}(\vv)|:=\sqrt{\det(DG_{\mY}^{\top}DG_{\mY})}$, $DG_{\mY}=-\mJ_{\tilde F_{\mY}}(\vv)^{-1}\mR$, and $\mR=[\mI;\tan\mTheta]\in\R^{2n\times n}$.

Let $\Lambda(\vv_{1:T};\mY,\mY'):=\log\bigl(p_{\vv}(\vv_{1:T}\mid\mY)/p_{\vv}(\vv_{1:T}\mid\mY')\bigr)$ denote the LLR between the pushforward densities. The mechanism is $(\varepsilon,\delta)$-PDP if $\Pr[|\Lambda|>\varepsilon]\le\delta$. By~\eqref{eq:pushforward}, $\Lambda$ decomposes as
\begin{align}
\Lambda &= \underbrace{\log\frac{f_{\vp}(\vp^{\mY}_{1:T})}{f_{\vp}(\vp^{\mY'}_{1:T})}}_{\text{Term I (injection likelihood)}}
+ \underbrace{\sum_{t=1}^T\log\frac{|J_{\mY'}(\vv_t)|}{|J_{\mY}(\vv_t)|}}_{\text{Term II (Jacobian ratio)}},
\label{eq:llr_decomp}
\end{align}
where $\vp^{\mY}_{1:T}$ denotes the active-load trajectory implied by $\vv_{1:T}$ under~$\mY$. Term~II is geometric and deterministic on the regular operating region; Term~I depends on the realized synthetic load draw and is controlled in high probability through the Gaussian online samples. We bound them separately and combine via a union bound.

The bound depends on three types of quantities: the conditioning of the power-flow map, the sensitivity of implied log-loads to admittance perturbations, and the adjacency radius after Kron reduction. Let $d_{\max}$ denote the maximum node degree of the reduced union network---that is, of the union of the branch sets of $\mY$ and $\mY'$ after Kron reduction. We use the
Wirtinger factor
\begin{equation}
\label{eq:Mtilde_def}
\tilde\mM(\vv)=
\begin{pmatrix}
\diag(\vs/\vv^2)&\bar\mY\\
\mY&\diag(\bar\vs/\bar\vv^2)
\end{pmatrix},
\end{equation}
where $s_i=v_i(\bar\mY\bar\vv+\bar\vb)_i$. With $\tilde\mM(\vv)$ defined in~\eqref{eq:Mtilde_def}, we then define the worst-case operator norm over the adjacent neighborhood as
\begin{equation}
\label{eq:Mstar_def}
\|\tilde\mM^{-1}\|_\star:=\sup_{\mY''_{\mathrm{full}}\sim_r\mY_{\mathrm{full}}}\;\sup_{\vv\in\gS_0}\|\tilde\mM_{\mY''}(\vv)^{-1}\|_{\mathrm{op}}.
\end{equation}
The per-class entrywise sensitivity
\begin{equation}
\label{eq:dl_gamma_def}
d_\ell:=V_{\max}^2\sqrt{d_{\max}}/p_{\min}^{(\ell)}, \quad \gamma^{(\ell)}:=\vone^{\top}|(\mSigma^{(\ell)})^{-1}|\vone,
\end{equation}
captures the worst-case row-wise admittance-to-log-load amplification for class~$\ell$. With $C_\star:=\sqrt 2(1+\sqrt n V_{\max}/V_{\min})$, these constants then define
\begin{equation}
\label{eq:alpha_def}
\alpha:=\|\tilde\mM^{-1}\|_\star\,C_\star\,\kappa_{\mathrm{Kron}}\,r .
\end{equation}

\begin{lemma}
\label{lem:termII}
Under $\alpha<1/4$ with $\alpha$ from~\eqref{eq:alpha_def},
\begin{equation}
\label{eq:lemII_bound}
|\Lambda_{\mathrm{II}}|\;\le\; \frac{T\sqrt n\,\alpha(2+\alpha)}{2(1-4\alpha)}\quad\text{(deterministically).}
\end{equation}
\end{lemma}

This deterministic geometry term is independent of the synthetic-load covariance, so increasing load randomness does not reduce volume-element distortion.

Term~I involves the online synthetic load draw; after whitening, its random part is controlled by a $\chi^2_{nT}$ tail on the operating event. Define the uniform whitened-shift bound
\begin{equation}
\label{eq:psibar_def}
\bar\psi^{\,2}:=(\kappa_{\mathrm{Kron}}\,r)^2\sum_{\ell=1}^L d_\ell^{\,2}\gamma^{(\ell)},
\end{equation}
and the $\chi^2_{nT}$ tail factor
\begin{equation}
\label{eq:tau_def}
\tau(\delta_R):=\sqrt{nT+2\sqrt{nT\log(1/\delta_R)}+2\log(1/\delta_R)}.
\end{equation}

\begin{lemma}
\label{lem:termI}
For any $\delta_R\in(0,1)$, with probability at least $1-\delta_R$ over the online Gaussian draws,
\begin{equation}
\label{eq:lemI_bound}
|\Lambda_{\mathrm I}|\le\bar\psi\,\tau(\delta_R)+\tfrac12\bar\psi^{\,2}+\kappa_{\mathrm{Kron}}\,r\!\sum_{\ell=1}^L\! d_\ell\sqrt{\gamma^{(\ell)}|\gC_\ell|}\sqrt{\vone^{\top}\mSigma^{(\ell)}\vone}.
\end{equation}
\end{lemma}

Combining Lemma~\ref{lem:termII}'s deterministic bound with the high-probability event of Lemma~\ref{lem:termI}, and accounting for the feasibility-event failure $\gE(\mY,\mY')^c$ via a union bound, yields the main result.

\begin{theorem}
\label{thm:approx_dp}
Condition on the fitted DP-GMM parameters $(\vmu^{(\ell)},\mSigma^{(\ell)})$, and suppose $\delta_{\gE}$ from~\eqref{eq:delta_E_def} is finite. Under the log-load model~\eqref{eq:loadclasses}, the admissibility condition $\alpha<1/4$, and structured $r$-adjacency on $\mY_{\mathrm{full}}$ (Def.~\ref{def:dual_adjacency}), for any analytic Gaussian-tail level $\delta_R\in(0,1)$, the online release in Algorithm~\ref{alg:voltage_release} is then $(\varepsilon,\,\delta_R+\delta_{\gE})$-PDP with
\begin{equation}
\label{eq:eps_delta}
\varepsilon\;=\;B \;+\; \bar\psi\,\tau(\delta_R),
\end{equation}
where the deterministic bias is
\begin{equation}
\label{eq:B_total}
\begin{aligned}
B&=\frac{T\sqrt n\,\alpha(2+\alpha)}{2(1-4\alpha)}+\tfrac12\bar\psi^{\,2}\\
&\quad+\kappa_{\mathrm{Kron}}\,r\sum_{\ell=1}^L d_\ell\sqrt{\gamma^{(\ell)}|\gC_\ell|}\sqrt{\vone^{\top}\mSigma^{(\ell)}\vone},
\end{aligned}
\end{equation}
$\bar\psi$ is given by~\eqref{eq:psibar_def}, and $\tau(\delta_R)$ by~\eqref{eq:tau_def}.
\end{theorem}

The first summand of $B$ is the covariance-independent Jacobian cost; the remaining terms come from the injection-density ratio. In the homogeneous isotropic case below, only the stochastic term decays with load dispersion, leaving a deterministic floor from the volume element and lognormal shift. The proof is in Appendix~\ref{app:thm_proof}.

\begin{remark}
\label{rem:scope}
Theorem~\ref{thm:approx_dp} is an admittance-side statement conditional on the fitted DP-GMM and regular operating conditions. Historical loads are protected separately by the offline DP-GMM fit; a joint adjacency changing both the load data and $\mY$ would compose that load-DP budget with the admittance-side bound above. The result is therefore a conditional PDP bound under Def.~\ref{def:dual_adjacency}, not an unconditional topology-privacy claim.
\end{remark}

Specializing to a single homogeneous class with isotropic covariance isolates the dependence on adjacency radius, load dispersion, network degree, and release horizon.

\begin{corollary}
\label{cor:single_class}
Suppose $L=1$ and $\mSigma^{(1)}=\sigma^2\mI_T$. Under the assumptions of Theorem~\ref{thm:approx_dp}, for any $\delta_R\in(0,1)$ the online release in Algorithm~\ref{alg:voltage_release} is $(\varepsilon,\,\delta_R+\delta_{\gE})$-PDP with $\eta:=\kappa_{\mathrm{Kron}}rV_{\max}^2/(p_{\min}\sigma)$ and
\begin{equation}
\label{eq:eps_corollary}
\begin{aligned}
\varepsilon \;\le{}& \underbrace{\frac{T\sqrt n\,\alpha(2+\alpha)}{2(1-4\alpha)}}_{\textnormal{Jacobian geometry}}
\;+\; \eta\sqrt{d_{\max}T}\,\tau(\delta_R)\\
&\quad+\;\eta\sigma\sqrt{n d_{\max}}\,T
\;+\; O\!\left(d_{\max}T\eta^2\right).
\end{aligned}
\end{equation}
\end{corollary}

The random tail term in Corollary~\ref{cor:single_class} decreases like $r/\sigma$ up to fixed horizon and degree factors, so larger synthetic-load dispersion helps hide small admittance perturbations. The Jacobian term and the linear deterministic term, however, persist regardless of $\sigma$: load-side randomization reduces the admittance-side privacy cost but cannot eliminate it.

\section{Empirical Evaluation}
\label{sec:eval}

We evaluate the admittance-side privacy--fidelity trade-off on the IEEE 123-bus feeder using the OEDI dataset~\cite{OEDI_Dataset_5773}. The feeder is compiled in OpenDSS and Kron-reduced. Each release contains one day of voltage phasors with $T=96$ samples at 15-minute resolution. Since Theorem~\ref{thm:approx_dp} contains the worst-case conditioning factor $\|\tilde\mM^{-1}\|_\star$, we use a Monte Carlo calibrated threshold $\mu_0$ and report the corresponding exceedance probability $\delta_M$. We also report an upper-confidence estimate $\widehat\delta_{\gE}$ for violations of the operating event over the tested perturbation ensemble. We report the empirical guarantee as $(\varepsilon,\delta_R+\delta_M+\widehat\delta_{\gE})$, where $\varepsilon$ is the per-day admittance-side privacy level and $\delta_R$ the analytic Gaussian-tail level; the offline load-DP budget $\varepsilon_{\rm load}$ remains separate.

We compare DP-GMM\,$\to$\,PF with three Gaussian-output baselines: joint voltage noise calibrated to the larger load/admittance sensitivity, DP-GMM loads plus Gaussian voltage noise, and noisy loads~\cite{gergelyDream,eibl2017differential,barbosa2014lightweight} plus Gaussian voltage noise. Unstructured Gaussian perturbations of~$\mY$ are excluded because they violate OpenDSS sparsity and shunt constraints.

Fidelity is measured by the Wasserstein-1 distance between released and non-private daily voltage-magnitude distributions. For each target admittance-side $\varepsilon\in\{25,30,50,100,200\}$, the proposed method reports the best value over a grid of $\varepsilon_{\rm load}$ values, giving an empirical frontier rather than a single fixed load-DP operating point. We average over $20$ runs.

\begin{figure}[t]
    \centering
    \includegraphics[width=0.63\linewidth]{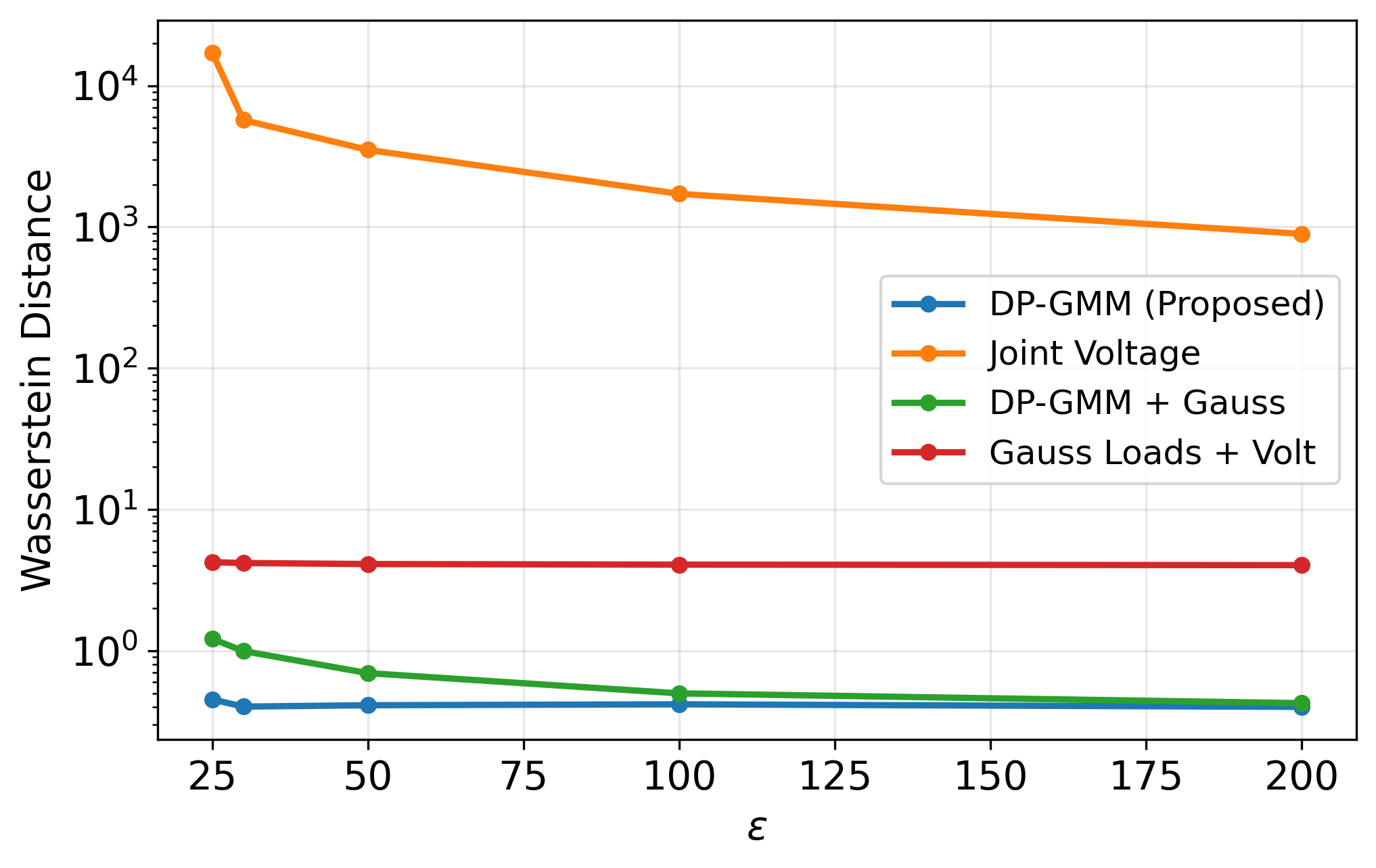}
    \caption{Wasserstein-1 voltage-magnitude distortion on the IEEE 123-bus feeder versus per-day privacy budget~$\varepsilon$. DP-GMM\,$\to$\,PF achieves the lowest distortion.}
    \label{fig:w1}
\end{figure}

Fig.~\ref{fig:w1} shows that DP-GMM\,$\to$\,PF consistently yields smaller voltage-magnitude distortion than the Gaussian-output baselines. The gap confirms that the pushforward randomness introduced by synthetic loads already provides sufficient distributional spread; adding independent voltage-output noise on top of it mainly degrades fidelity.

\section{Conclusion}
\label{sec:conclusion}
We presented a two-stage mechanism that combines a DP-GMM fitted to historical loads with AC power flow on the true network to release synthetic voltage phasors. Load-record privacy comes from the offline fit, while the online stage admits a conditional PDP bound (Theorem~\ref{thm:approx_dp}) under structured admittance perturbations and regular operating conditions. On the IEEE 123-bus feeder, the pushforward randomness from synthetic loads provides sufficient distributional spread that no additional voltage-output noise is needed, yielding markedly better fidelity than Gaussian-output baselines. The guarantee is conditional on the adjacency structure of Def.~\ref{def:dual_adjacency} and does not extend to arbitrary topology changes.

\bibliographystyle{IEEEtran}
\bibliography{ref_con}

@IEEEtranBSTCTL{IEEEabrvrefs,
  CTLuse_forced_etal       = "yes",
  CTLmax_names_forced_etal = "3",
  CTLnames_show_etal       = "1"
}

@article{Hamann2024FoundationModels,
  author  = {Hamann, Hendrik F. and Brunschwiler, Thomas and Gjorgiev, Blazhe and
             Martins, Leonardo S. A. and Puech, Alban and Varbella, Anna and
             Weiss, Jonas and Bernabe-Moreno, Juan and Blondin Mass\'{e}, Alexandre and
             Choi, Seong and Foster, Ian and Hodge, Bri-Mathias and Jain, Rishabh and
             Kim, Kibaek and Mai, Vincent and Mirall\`{e}s, Fran\c{c}ois and
             De Montigny, Martin and Ramos-Lea\~{n}os, Octavio and Supr\^{e}me, Hussein and
             Xie, Le and Youssef, El-Nasser S. and Zinflou, Arnaud and
             Belyi, Alexander J. and Bessa, Ricardo J. and Bhattarai, Bishnu Prasad and
             Schmude, Johannes and Sobolevsky, Stanislav},
  title   = {Foundation Models for the Electric Power Grid},
  journal = {Joule},
  volume  = {8},
  number  = {12},
  pages   = {3245--3258},
  year    = {2024},
  doi     = {10.1016/j.joule.2024.11.002}
}

@article{gillioz2025large,
  title={A large synthetic dataset for machine learning applications in power transmission grids},
  author={Gillioz, Marc and Dubuis, Guillaume and Jacquod, Philippe},
  journal={Scientific Data},
  volume={12},
  number={1},
  pages={168},
  year={2025},
  publisher={Nature Publishing Group UK London}
}

@article{meiser2024survey,
  title={A survey on the use of synthetic data for enhancing key aspects of trustworthy AI in the energy domain: Challenges and opportunities},
  author={Meiser, Michael and Zinnikus, Ingo},
  journal={Energies},
  volume={17},
  number={9},
  pages={1992},
  year={2024},
  publisher={MDPI}
}

@article{shukla2025ai,
  title={AI-based synthetic data generation techniques for improved fault classification in power systems},
  author={Shukla, Priyanka Khirwadkar and Deepa, K},
  journal={Ain Shams Engineering Journal},
  volume={16},
  number={8},
  pages={103485},
  year={2025},
  publisher={Elsevier}
}

@article{currie2023data,
  title={Data privacy for the grid: Toward a data privacy standard for inverter-based and distributed energy resources},
  author={Currie, Robert and Peisert, Sean and Scaglione, Anna and Shumavon, Aram and Ravi, Nikhil},
  journal={IEEE Power and Energy Magazine},
  volume={21},
  number={5},
  pages={48--57},
  year={2023},
  publisher={IEEE}
}

@article{liu2025differentially,
  title={Differentially Private Distribution Release of Gaussian Mixture Models via KL-Divergence Minimization},
  author={Liu, Hang and Scaglione, Anna and Peisert, Sean},
  journal={arXiv preprint arXiv:2506.03467},
  year={2025}
}

@article{dwork2014algorithmic,
  title={The algorithmic foundations of differential privacy},
  author={Dwork, Cynthia and Roth, Aaron and others},
  journal={Foundations and Trends{\textregistered} in Theoretical Computer Science},
  volume={9},
  number={3--4},
  pages={211--407},
  year={2014},
  publisher={Now Publishers, Inc.}
}

@inproceedings{machanavajjhala2008privacy,
  title={Privacy: Theory meets practice on the map},
  author={Machanavajjhala, Ashwin and Kifer, Daniel and Abowd, John and Gehrke, Johannes and Vilhuber, Lars},
  booktitle={2008 IEEE 24th international conference on data engineering},
  pages={277--286},
  year={2008},
  organization={IEEE}
}

@inproceedings{sandberg2015differentially,
  title={Differentially private state estimation in distribution networks with smart meters},
  author={Sandberg, Henrik and D{\'a}n, Gy{\"o}rgy and Thobaben, Ragnar},
  booktitle={2015 54th IEEE conference on decision and control (CDC)},
  pages={4492--4498},
  year={2015},
  organization={IEEE}
}

@article{ravi2022differentially,
  title={Differentially private K-means clustering applied to meter data analysis and synthesis},
  author={Ravi, Nikhil and Scaglione, Anna and Kadam, Sachin and Gentz, Reinhard and Peisert, Sean and Lunghino, Brent and Levijarvi, Emmanuel and Shumavon, Aram},
  journal={IEEE transactions on smart grid},
  volume={13},
  pages={4801--4814},
  year={2022},
  publisher={IEEE}
}

@InProceedings{gergelyDream,
author="{\'A}cs, Gergely
and Castelluccia, Claude",
editor="Filler, Tom{\'a}{\v{s}}
and Pevn{\'y}, Tom{\'a}{\v{s}}
and Craver, Scott
and Ker, Andrew",
title="I Have a DREAM! (DiffeRentially privatE smArt Metering)",
booktitle="Information Hiding",
year="2011",
publisher="Springer Berlin Heidelberg",
address="Berlin, Heidelberg",
pages="118--132",
isbn="978-3-642-24178-9"
}

@article{eibl2017differential,
  title={Differential privacy for real smart metering data},
  author={Eibl, G{\"u}nther and Engel, Dominik},
  journal={Computer Science-Research and Development},
  volume={32},
  number={1},
  pages={173--182},
  year={2017},
  publisher={Springer}
}

@inproceedings{barbosa2014lightweight,
  title={Lightweight privacy for smart metering data by adding noise},
  author={Barbosa, Pedro and Brito, Andrey and Almeida, Hyggo and Claus, Sebastian},
  booktitle={Proceedings of the 29th Annual ACM Symposium on Applied Computing},
  pages={531--538},
  year={2014}
}

@article{huang2022dpwgan,
  title={DPWGAN: High-quality load profiles synthesis with differential privacy guarantees},
  author={Huang, Jiaqi and Huang, Qiushi and Mou, Gaoyang and Wu, Chenye},
  journal={IEEE Transactions on Smart Grid},
  volume={14},
  number={4},
  pages={3283--3295},
  year={2023},
  publisher={IEEE}
}

@article{fioretto2019differential,
  title={Differential privacy for power grid obfuscation},
  author={Fioretto, Ferdinando and Mak, Terrence W. K. and Van Hentenryck, Pascal},
  journal={IEEE Transactions on Smart Grid},
  volume={11},
  number={2},
  pages={1356--1366},
  year={2020},
  publisher={IEEE}
}

@article{smith2021realistic,
  title={Realistic differentially-private transmission power flow data release},
  author={Smith, David and Geth, Frederik and Vercoe, Elliott and Feutrill, Andrew and Ding, Ming and Chan, Jonathan and Foster, James and Rakotoarivelo, Thierry},
  journal={arXiv preprint arXiv:2103.14036},
  year={2021}
}

@article{deka2020topology,
  title={Topology Estimation Using Graphical Models in Multi-Phase Power Distribution Grids},
  author={Deka, Deepjyoti and Chertkov, Michael and Backhaus, Scott},
  journal={IEEE Transactions on Power Systems},
  volume={35},
  number={3},
  pages={1663--1673},
  year={2020},
  doi={10.1109/TPWRS.2019.2897004}
}

@article{liao2019urban,
  title={Unbalanced Multi-Phase Distribution Grid Topology Estimation and Bus Phase Identification},
  author={Liao, Yizheng and Weng, Yang and Liu, Guangyi and Zhao, Zhongyang and Tan, Chin Woo and Rajagopal, Ram},
  journal={IET Smart Grid},
  volume={2},
  number={4},
  pages={557--570},
  year={2019},
  doi={10.1049/iet-stg.2018.0291}
}

@article{deka2023tutorial,
  title={Learning Distribution Grid Topologies: A Tutorial},
  author={Deka, Deepjyoti and Kekatos, Vassilis and Cavraro, Guido},
  journal={IEEE Transactions on Smart Grid},
  volume={15},
  number={1},
  pages={999--1013},
  year={2024},
  doi={10.1109/TSG.2023.3271902}
}

@article{yuan2023inverse,
  title={Inverse Power Flow Problem},
  author={Yuan, Ye and Low, Steven H. and Ardakanian, Omid and Tomlin, Claire J.},
  journal={IEEE Transactions on Control of Network Systems},
  volume={10},
  number={1},
  pages={261--273},
  year={2023},
  doi={10.1109/TCNS.2022.3199084}
}

@article{turowski2024review,
  title={Generating Synthetic Energy Time Series: A Review},
  author={Turowski, M. and Heidrich, B. and Weing{\"a}rtner, L. and Springer, L. and Phipps, K. and Sch{\"a}fer, B. and Mikut, R. and Hagenmeyer, V.},
  journal={Renewable and Sustainable Energy Reviews},
  volume={206},
  pages={114842},
  year={2024},
  doi={10.1016/j.rser.2024.114842}
}

@article{munkhammar2014characterizing,
  title={Characterizing probability density distributions for household electricity load profiles from high-resolution electricity use data},
  author={Munkhammar, Joakim and Ryd{\'e}n, Jesper and Wid{\'e}n, Joakim},
  journal={Applied Energy},
  volume={135},
  year={2014},
  publisher={Elsevier}
}

@article{kuusela2015practical,
  title={Practical lognormal framework for household energy consumption modeling},
  author={Kuusela, Pirkko and Norros, Ilkka and Weiss, Robert and Sorasalmi, Tomi},
  journal={Energy and Buildings},
  volume={108},
  year={2015},
  publisher={Elsevier}
}

@misc{OEDI_Dataset_5773,
title = {Sample {IEEE123} Bus system for {OEDI} {SI}},
author = {Elgindy, Tarek and Balasubramaniam, Karthikeyan},
abstractNote = {Time series load and PV data from an IEEE123 bus system. An example electrical system, named the OEDI SI feeder, is used to test the workflow in a co-simulation. The system used is the IEEE123 test system, which is a well studied test system (see link below to IEEE PES Test Feeder), but some modifications were made to it to add some solar power modules and measurements on the system.



The aim of this project is to create an easy-to-use platform where various types of analytics can be performed on a wide range of electrical grid datasets. The aim is to establish an open-source library of algorithms that universities, national labs and other developers can contribute to which can be used on both open-source and proprietary grid data to improve the analysis of electrical distribution systems for the grid modeling community. OEDI Systems Integration (SI) is a grid algorithms and data analytics API created to standardize how data is sent between different modules that are run as part of a co-simulation.



The readme file included in the S3 bucket provides information about the directory structure and how to use the algorithms. The sensors.json file is used to define the measurement locations.},
year = {2022},
howpublished = {Open Energy Data Initiative (OEDI), National Renewable Energy Laboratory, Dataset},
note = {doi: 10.25984/2228282, accessed: 2026-04-16}
}

@article{dvorkin2023differentially,
  title={Differentially private algorithms for synthetic power system datasets},
  author={Dvorkin, Vladimir and Botterud, Audun},
  journal={IEEE Control Systems Letters},
  volume={7},
  pages={2053--2058},
  year={2023},
  publisher={IEEE}
}

@article{laurent2000adaptive,
  title={Adaptive estimation of a quadratic functional by model selection},
  author={Laurent, Beatrice and Massart, Pascal},
  journal={Annals of statistics},
  pages={1302--1338},
  year={2000},
  publisher={JSTOR}
}

@article{zhang2026reconstruction,
  title={Reconstruction Limits for Repeated Differentially Private Aggregates: A Cramer-Rao Perspective on Query Geometry},
  author={Zhang, Chenyue and Campbell, Andrew and Scaglione, Anna and Peisert, Sean},
  journal={arXiv preprint arXiv:2606.19275},
  year={2026}
}

@inproceedings{zhang2023product,
  title={Product graph learning from multi-attribute graph signals with inter-layer coupling},
  author={Zhang, Chenyue and He, Yiran and Wai, Hoi-To},
  booktitle={ICASSP 2023-2023 IEEE International Conference on Acoustics, Speech and Signal Processing (ICASSP)},
  pages={1--5},
  year={2023},
  organization={IEEE}
}

\appendices
\section{Proof of Theorem~\ref{thm:approx_dp}}
\label{app:thm_proof}

By~\eqref{eq:llr_decomp}, $\Lambda=\Lambda_{\mathrm I}+\Lambda_{\mathrm{II}}$; we bound the two terms separately and combine them below.

\begin{proof}[Proof of Lemma~\ref{lem:termII}]
By the implicit function theorem and the Wirtinger factorization $\mJ_{\tilde F_{\mY}}=\mD(\vv)\tilde\mM(\vv)$ with $\mD$ independent of~$\mY$, $DG_{\mY'}=(\mI+\mK)^{-1}DG_{\mY}$ for $\mK:=\tilde\mM^{-1}\Delta\tilde\mM$. For a thin SVD $DG_{\mY}=\mU_G\mSigma_G\mV_G^{\top}$, the Gramian ratio is $\Lambda_{\mathrm{II}}^{(t)}=\tfrac12\log\det(\mI_n-\mW(\vv_t))$, where $\mW=\mU_G^{\top}(\mI-\mS^{-1})\mU_G$ and $\mS=(\mI+\mK)(\mI+\mK)^{\top}$. Since $\mI-\mS^{-1}=\mS^{-1}(\mK+\mK^{\top}+\mK\mK^{\top})$ and $\|\mK\|_F\le\alpha$, $\|\mW\|_F\le\alpha(2+\alpha)/(1-\alpha)^2<1$ for $\alpha<1/4$. The bound $|\log\det(\mI_n-\mW)|\le\sqrt n\|\mW\|_F/(1-\|\mW\|_F)$ then gives the stated per-step bound; summing over $t$ proves the claim.
\end{proof}

\begin{proof}[Proof of Lemma~\ref{lem:termI}]
For bus $k\in\gC_\ell$, let $\vxi_k,\vxi'_k$ denote the implied log-loads under $\mY,\mY'$. A midpoint expansion of the log-normal density gives
\begin{equation*}
\Lambda_{\mathrm I}^{(k)}=\vDelta_k^{\top}(\mSigma^{(\ell)})^{-1}\bigl(\vmu^{(\ell)}-\mSigma^{(\ell)}\vone-\bar\vxi_k\bigr),
\end{equation*}
with $\vDelta_k:=\vxi_k-\vxi'_k$ and $\bar\vxi_k:=\tfrac12(\vxi_k+\vxi'_k)$. Setting $\vz^{\mY}_k:=(\mSigma^{(\ell)})^{-1/2}(\vxi_k-\vmu^{(\ell)})$ and $\vpsi_k:=(\mSigma^{(\ell)})^{-1/2}\vDelta_k$, we have $\vz^{\mY}_k\sim\mathcal N(\vzero,\mI_T)$ and
\begin{equation*}
\Lambda_{\mathrm I}^{(k)}=-\vpsi_k^{\top}\vz^{\mY}_k+\tfrac12\|\vpsi_k\|^2-\vpsi_k^{\top}\vbeta^{(\ell)},
\end{equation*}
where $\vbeta^{(\ell)}:=(\mSigma^{(\ell)})^{1/2}\vone$. On $\gE(\mY,\mY')$, the log map is $1/p^{(\ell)}_{\min}$-Lipschitz and $|p_k^{\mY}-p_k^{\mY'}|\le V_{\max}^2\sqrt{d_{\max}}\|(\Delta\mY)_{k,:}\|_2$, so the precision-sum bound and reduced-row aggregation give $\sum_k\|\vpsi_k(\vv)\|^2\le(\kappa_{\mathrm{Kron}}r)^2\sum_\ell d_\ell^2\gamma^{(\ell)}=\bar\psi^2$. Hence $|\sum_k\vpsi_k^\top\vz_k^{\mY}|\le\bar\psi\|\vz^{\mY}\|_2$, and Laurent--Massart~\cite{laurent2000adaptive} gives $\|\vz^{\mY}\|_2\le\tau(\delta_R)$ with probability at least $1-\delta_R$. Finally, the quadratic term is at most $\tfrac12\bar\psi^2$, while class-wise Cauchy--Schwarz on $\sum_k\vpsi_k^\top\vbeta^{(\ell_k)}$ gives the third term in~\eqref{eq:lemI_bound}.
\end{proof}

\noindent\emph{Combining.} Under the unconditioned online Gaussian draw, $\Pr(\|\vz^{\mY}\|_2>\tau(\delta_R))\le\delta_R$ by Laurent--Massart~\cite{laurent2000adaptive}. On $\gE(\mY,\mY')\cap\{\|\vz^{\mY}\|_2\le\tau(\delta_R)\}$ the deterministic and stochastic bounds in Lemmas~\ref{lem:termII} and~\ref{lem:termI} yield $|\Lambda|\le B+\bar\psi\tau(\delta_R)$ with $B$ as in~\eqref{eq:B_total}. A union bound over $\gE(\mY,\mY')^c$ and the Gaussian-tail event then gives $\Pr[|\Lambda|>\varepsilon]\le\delta_R+\delta_{\gE}$ with $\varepsilon=B+\bar\psi\tau(\delta_R)$, i.e.\ $(\varepsilon,\delta_R+\delta_{\gE})$-PDP. \hfill\IEEEQEDhere

\section{Proof of Corollary~\ref{cor:single_class}}
\label{app:cor_proof}

\begin{proof}
Let $p_{\min}:=p_{\min}^{(1)}$. Then for $L=1$ and $\mSigma=\sigma^2\mI_T$,
\[
d_1=\frac{V_{\max}^2\sqrt{d_{\max}}}{p_{\min}},\qquad
\gamma^{(1)}=\vone^{\top}|(\sigma^2\mI_T)^{-1}|\vone=\frac{T}{\sigma^2},
\]
so the single-class whitened radius in~\eqref{eq:psibar_def} is
\[
\bar\psi_{\mathrm{hom}}
=\frac{\kappa_{\mathrm{Kron}}r\,V_{\max}^2\sqrt{d_{\max}\,T}}{p_{\min}\sigma}.
\]
Substituting in Theorem~\ref{thm:approx_dp} gives the Jacobian term, the
$\bar\psi_{\mathrm{hom}}\tau(\delta_R)$ tail, and the
$O(\bar\psi_{\mathrm{hom}}^2)$ term in~\eqref{eq:eps_corollary}. The remaining
load-density bias is
\begin{align*}
R_{\mathrm{LN}}
&=\kappa_{\mathrm{Kron}}r\,d_1\,\sqrt{\gamma^{(1)} n}\sqrt{\vone^\top\sigma^2\mI_T\vone}\\
&=\kappa_{\mathrm{Kron}}r\,\frac{V_{\max}^2\sqrt{n\,d_{\max}}}{p_{\min}}\,T. \qedhere
\end{align*}
\end{proof}

\end{document}